\documentclass[reprint, amsmath,amssymb,aps,]{revtex4-2}

\usepackage{mathbbol}

\usepackage{graphicx,color}
\usepackage{amsmath,amssymb,bm,amsthm,amstext}
\usepackage{mathtools}
\usepackage{dsfont}
\usepackage{simplewick}
\usepackage{braket}
\usepackage{qcircuit}
\usepackage{array}
\usepackage{soul}
\usepackage{dcolumn}
\usepackage[scr]{rsfso}
\usepackage{booktabs}
\usepackage{makecell}

 \DeclareUnicodeCharacter{2223}{\ensuremath{\mid}}

\begin{document}
\pagecolor{white}

\preprint{APS/123-QED}

\title{Universal physical reservoir computing with dipole-coupled nanoscale magnets}

\author{Md Fahim F Chowdhury}
\affiliation{$^1$Department of Mechanical and Nuclear Engineering, Virginia Commonwealth University, Richmond, VA 23284, USA}

\author{Prosenjit Das}
\affiliation{$^1$Department of Mechanical and Nuclear Engineering, Virginia Commonwealth University, Richmond, VA 23284, USA}

\author{Md Mahadi Rajib}
\affiliation{$^1$Department of Mechanical and Nuclear Engineering, Virginia Commonwealth University, Richmond, VA 23284, USA}

\author{Jayasimha Atulasimha}
\thanks{Correspondence: jatulasimha@vcu.edu}
\affiliation{$^1$Department of Mechanical and Nuclear Engineering, Virginia Commonwealth University, Richmond, VA 23284, USA}
\affiliation{$^2$Department of Electrical and Computer Engineering, Virginia Commonwealth University, Richmond, VA 23284, USA}

\date{\today}

\begin{abstract}
Physical reservoir computing (PRC) utilizes a physical system to perform computation and can be efficiently used in edge devices due to their non-linear and complex dynamics. In this work, an irregular array of shape-anisotropic dipole-coupled planar nanomagnets is used to perform complex tasks efficiently. The input nanomagnet is driven by the input data for a specific task encoded by its anisotropy and controls its magnetization dynamics. The input nanomagnet is proximal to other nanoscale magnets and therefore couples to them through a strong dipole-interaction. Overall, the magnetization dynamics of this system provides nonlinearity, temporal delay, and facilitates higher-dimensional transformations of the input signals. To evaluate the computational capabilities in dynamical systems, we performed nonlinear autoregressive moving average (NARMA) and Lorenz attractor time series tasks with high accuracy. We also show a pattern recognition task with 5 math symbols with accuracy better than 90\% illustrating that the same nanomagnet based reservoir is capable of multiple prediction and classification tasks. The ease of design, fabrication, and simplicity of operation presented by this device gives the potential to be implemented readily in edge computing devices, while its versatility in performing different predication and classifications tasks demonstrates its universality in applications by just retraining the output layer with linear regression. Furthermore, we show that defects do not significantly degrade the performance of the reservoir. This establishes the feasibility of practical nanomagnetic reservoirs for a wide range of edge applications. 
\end{abstract}

\begin{figure*}[t]
\centering
\includegraphics[scale=0.155]{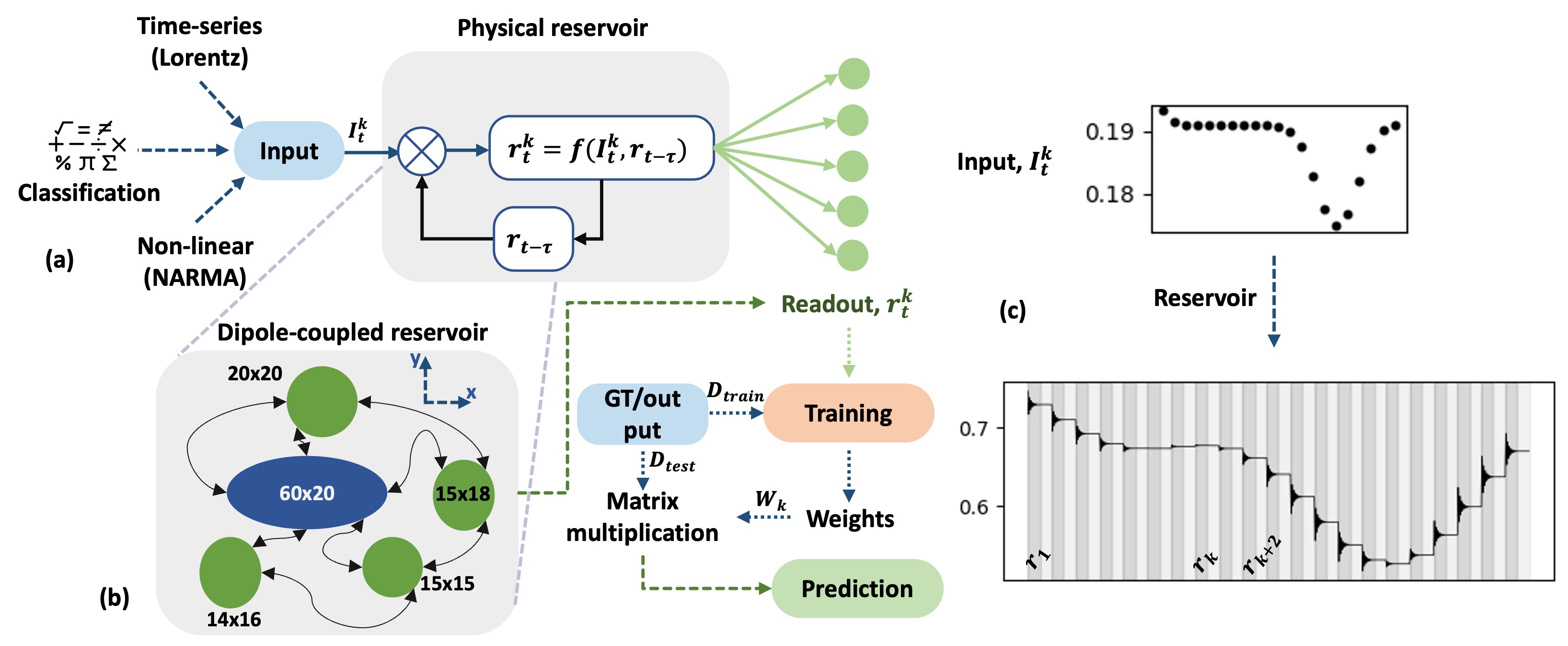}
\caption{
\textbf{Method and schematic of dipole-coupled physical reservoir.} \textbf{(a)} Flow chart of a typical physical reservoir working sequence. The input of a physical reservoir with non-linear dynamics is fed with different encoded inputs such as image, time series data. The higher-dimensional output data is trained with ground truth to obtain weights which is used to predict or classify data. \textbf{(b)} The dipole coupled reservoir implemented in this research. The data is fed through the input nanomagnet and readout is taken from all the nanomagnets. (The image not in scale) \textbf{(c)} Response of the dipole-coupled reservoir due to a time-series non-linear input.}
\label{simulationsetup}
\end{figure*}
\maketitle

\section{\label{sec:Intro}Introduction}

Training neural networks requires significant computational resources, leading to high hardware costs and energy consumption. Reservoir computing (RC) offers a promising alternative by minimizing training volume, leveraging a fixed nonlinear dynamical system. This approach enables efficient processing with weight optimization on at the end layer, making it suitable for hardware implementation at the edge \cite{jaeger2004harnessing, natschlager2002liquid, maass2002real}.

Reservoir computing is another computational framework based on recurrent neural networks (RNNs) \cite{williams1989learning, werbos1990backpropagation} derived from the echo state network (ESN) \cite{jaeger2001echo} and liquid state machines (LSM) \cite{lukovsevivcius2009reservoir}. Traditionally, RNNs are suitable for dynamic data processing such as time series data, since they can relay the temporal dependence of the inputs into the dynamics, which is known as short-term memory. Physical systems starting from the ocean wave to quantum systems have some memories and computation capability due to their inherent nonlinearity, which can be harnessed to form physical reservoirs to solve problems such as classification task and time-series data prediction \cite{nakajima2015information, haynes2015reservoir}. 

Edge computing is a distributed information processing system that process the data closer to their physical location. Key benefits of edge computing include decentralized, low-latency, reliable operation, etc \cite{cao2020overview}. However, their operation at the edge is constrained by limited computational resources due to limited energy availability.

Therefore, the physical reservoir must be energy-efficient to enable practical deployment in resource-constrained edge environments. An ideal physical reservoir computer (PRC) should exhibit key properties such as non-linearity, high dimensionality, separability, and strong approximation capabilities. In addition, it should feature minimal circuitry, support passive input feeding, and offer seamless integration with existing electronic systems.

Although many physical systems have been proposed in different fields as reservoir computing systems, such as classical electronics through digital logic \cite{snyder2013computational, alomar2016fpga, marinella2019efficient}, optoelectronic \cite{paquot2012optoelectronic, vandoorne2014experimental}, spintronics \cite{tanaka2019recent, torrejon2017neuromorphic}, biological, or quantum \cite{dudas2023quantum, kornjavca2024large, kornjavca2024large}, each physical system comes with their advantages and limitations. Among them, spintronic systems are well suited to a physical reservoir system due to their inherent memory and non-linearity, as well as inherent interactive non-linear dynamics, recurrence characteristic, and low energy consumption  \cite{tanaka2019recent, torrejon2017neuromorphic, bourianoff2018potential, pinna2020reservoir, jiang2019physical, siddiqui2019magnetic, tsunegi2019physical, edwards2023passive, nomura2021reservoir, rajib2022skyrmion, rajib2025magneto, nomura2019reservoir}. Spintronics PRCs can be implemented by spin-torque nano-oscillators (STNOs) \cite{markovic2019reservoir}, spin-wave systems \cite{watt2021enhancing}, skyrmion fabrics \cite{sun2023experimental} etc.

In this work, we propose a dipole-coupled planar nanomagnet based reservoir computer, which leverages the complex interactions between the magnets to perform nonlinear information processing. The underlying mechanism is governed by dipole-dipole interactions, where the local field generated by each dipole influences its neighbors, creating a network of coupled oscillators with interaction strength scaling as $1/r^3$ ($r$ is the distance between the nanomagnets) \cite{edwards2023passive, chowdhury2022focused}. This system exhibits strong non-linear dynamics, as dipole orientations respond non-linearly to external perturbations, enabling efficient transformation of input signals into a high-dimensional representation. While single nano-oscillators can be controlled efficiently \cite{chowdhury2024proximal, chowdhury2026coherent, niknam2022quantum} and used as a reservoir \cite{torrejon2017neuromorphic}, it lacks the advantages offered by the dipole-coupled system. The magnetic moment can be viewed as analogous to a neuron’s electrochemical potential, while dipolar interactions correspond to synaptic weights. The moments and their interactions can be tuned to adapt to a wide range of computational tasks and application needs potentially. Shape anisotropic variation further induce nonlinearity which can aid to the classification task as well as complex time-series task. Additionally, the collective dipole dynamics induces memory effects, where past states influence the present configuration due to slow relaxation processes, making the system well-suited for temporal information processing. 

We performed different time series tasks (Lorenz attractor), nonlinear task (non-linear autoregressive moving average or NARMA), classification (math symbol) etc. leveraging the inherent short-term memory and nonlinearity from the dipole-coupling of the reservoir. The input data are processed and normalized to feed into the nanomagnet, and the dynamics are obtained in higher dimension which are trained. The working principle of a PRC system is presented in Fig. 1. The proposed reservoir has a very small footprint, and data can be fed through voltage-controlled magnetic anisotropy (VCMA) \cite{atulasimha2016nanomagnetic, bhattacharya2018skyrmion, maruyama2009large, shiota2012induction, wang2012electric, rajanikanth2013magnetic} as well as magnetic field, spin-orbit-torque (SOT) \cite{lee2018field}, and spin-transfer-torque (STT) current \cite{slonczewski1996current, myers1999current, worledge2011spin, liu2012spin}. Furthermore, we were able to perform multiple tasks without any optimization of the material parameters and geometry of the reservoir, which indicates that this can be used as a universal reservoir for multiple tasks at the edge.

\begin{table}
\caption{\label{tab:simpar}List of parameters used in the simulation.}
\begin{ruledtabular}
\begin{tabular}{cc}
 \multicolumn{1}{c}{Parameters}&\multicolumn{1}{c}{Value}\\ \hline
Saturation magnetization ($\textbf{M}_s$) &  0.8$\times$10$^6$ Am$^{-1}$ \\
Gilbert damping constant ($\alpha$) & 0.1 \\
Exchange stiffness ($A_{\text{ex}}$) & 10$\times$10$^{-12}$ Jm$^{-1}$ \\
Maximum PMA constant ($K_{u1}$)
& 2.75$\times$10$^5$ Jm$^{-3}$ \\
Bias field 
($B^{\text{ext}}$) 
& 100 mT \\
Nanomagnet thickness ($t$) & 2 nm \\

\end{tabular}
\end{ruledtabular}
\end{table}

 \section{\label{sec:Micromagnetic simulation} Simulation Method}
The dipole-coupled nanomagnets are simulated with Mumax3 micromagnetic simulation software package. The details of the micromagnetic simulation are given in the method section. The magnetization of the nanomagnets in the reservoir is obtained and used as virtual nodes of the reservoir to train for any particular task. Each task and their work flows are better explained in the results section. The magnetization dynamics are obtained in response to the inputs solving the Landau-Lifshitz-Gilbert (LLG) equation \cite{vansteenkiste2014design}.

\begin{equation}\label{eq:LLG}
\dfrac{d\vec{m}}{dt}=-\frac{\gamma}{1+\alpha^2}[\vec{m} \times \mathcal{\vec{H}}_{\text{eff}}+\alpha(\vec{m} \times (\vec{m}\times\mathcal{\vec{H}}_{\text{eff}}))]
\end{equation}
Here, $\alpha$ is the Gilbert damping coefficient, $\gamma$ is the gyromagnetic ratio, $\vec{m}=\vec{M}/M_s$  is the normalized magnetization, where $\vec{M}$ is the magnetization and $M_s$ is the saturation magnetization.

\section{\label{sec:Results} Results and Discussion}

\begin{figure}
\centering
\includegraphics[width=\columnwidth]{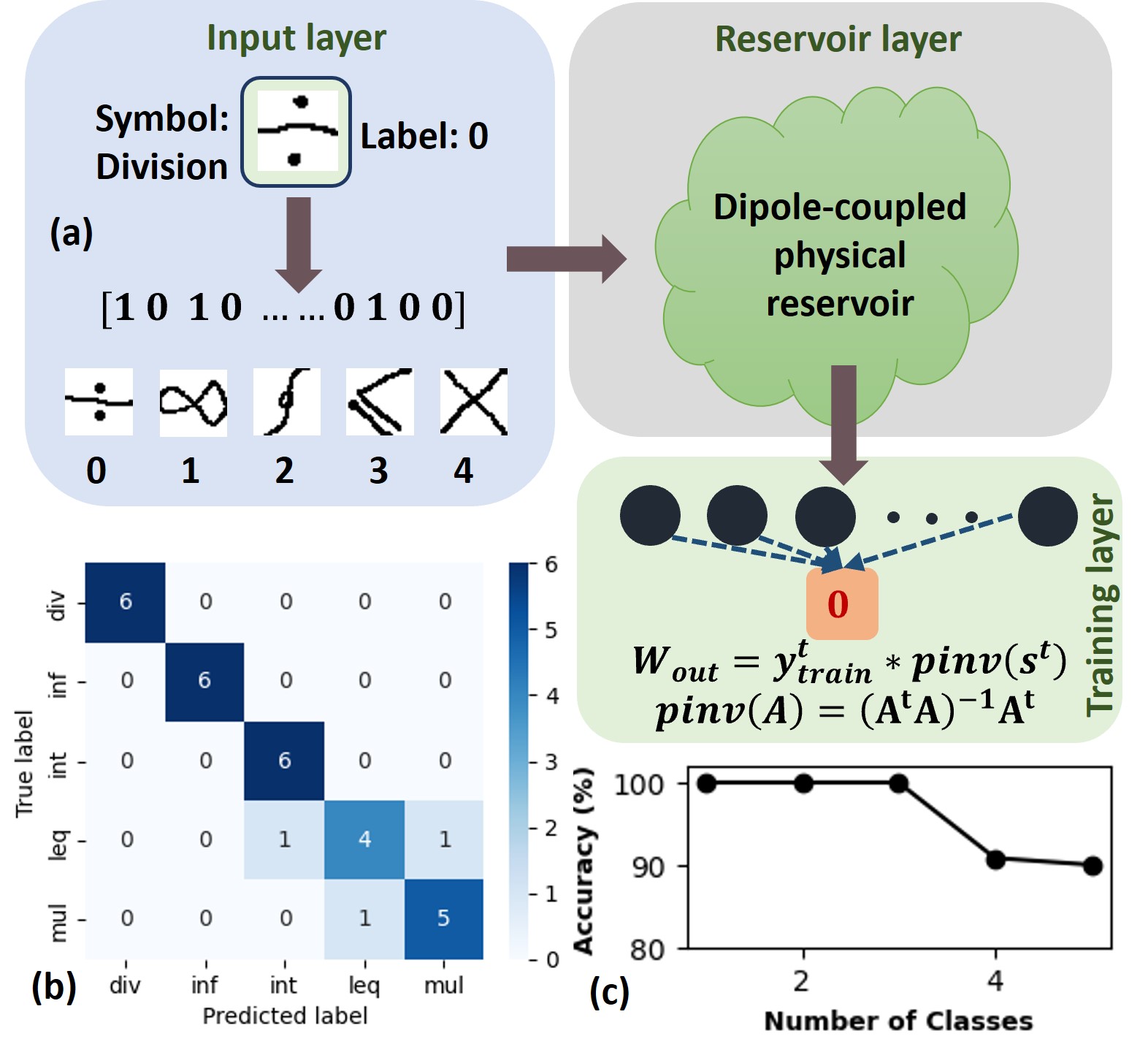}
\caption{{\textbf{Math symbol classification.} \textbf{(a)} 5 classes of math symbols are used to perform classification task. The symbols are encoded in the reservoir serially and the reservoir output is trained with pseudo-inverse technique. \textbf{(b)} Confusion matrix evaluating across 5 classes. The data set consists of 150 images, where 30 images from each symbol. \textbf{(c)}} Accuracy vs number of classes. 100\% accuracy up to 3 classes, ~90\% for 4 and 5 classes.}

\label{fig_mathsym}
\end{figure}

\subsection{\label{subsec:classification} Classification task: Math symbol}


The dipole-coupled reservoir, characterized by its inherent non-linearity and fading memory, is particularly well-suited for classification tasks. In this study, we evaluated its performance on a classification problem involving five distinct mathematical symbols. A representative sample from each of the class is shown in Fig. 2a, with their respective labels. For example, the samples of division symbol is labeled as 0. 

Prior to being input into the reservoir, each image sample undergoes preprocessing to extract useful reservoir dynamics. The original image, with a resolution of 32×32 pixels, is first vectorized into a one-dimensional array of size 1×1024. Since the images are grayscale, each pixel intensity ranges from 0 to 255. To simplify the input representation and reduce computational complexity, the pixel values are normalized and subsequently binarized into two levels using a fixed threshold of 100. Pixels with intensity values greater than or equal to 100 are assigned a value of 1, while those below the threshold are set to 0.

A total of 30 samples were collected for each of the five symbols, resulting in a dataset comprising 150 samples. The data set was then randomly partitioned into training and testing subsets, with 80\% of the data used for training and the remaining 20\% reserved for testing. During the training phase, the pseudo-inverse learning method was utilized to train the reservoir model. Upon evaluation, the reservoir achieved a classification accuracy of 90\% in the test set. The confusion matrix is shown in Fig. 2b. The reservoir achieves 100\% test accuracy for less than or equal to 3 classes, as shown in Fig. 2c. In each case, the classification is performed for all the possible combination of the 1 to 4 classes among the 5 classes. The results from these combinations were then averaged to yield the mean classification accuracy corresponding to each subset size.

\begin{equation}
\mathbf{W}_{\text{out}} = \mathbf{Y}_{\text{train}}^\top \cdot \text{pinv}(\mathbf{s_{\text{t}}}^\top)
\end{equation}
\begin{equation}
\text{pinv}(\mathbf{s_{\text{t}}}) = \left( \mathbf{s_{\text{t}}}^\top \mathbf{s_{\text{t}}} \right)^{-1} \mathbf{s_{\text{t}}}^\top
\end{equation}

We note that the accuracy can be increased with more sample data and with incorporating different pre-processing of the pixel stream of the symbols (e.g. binarization of the pixel values). Furthermore, more variation in the dataset with the number of samples will make the training more robust and will increase accuracy.

\subsection{\label{subsec:lorenz} Time series task: Lorenz system}
We explore the capabilities of physical reservoir computing systems in handling complex dynamical tasks. Specifically, we performed a time-dependent Lorenz attractor, a non-linear and deterministic chaotic system benchmark which represents a difficult prediction scenario \cite{lorenz2017deterministic}. The Lorenz chaotic time series data is given by the following differential equations: 

\begin{figure*}[t]
\centering
\includegraphics[scale=0.75]{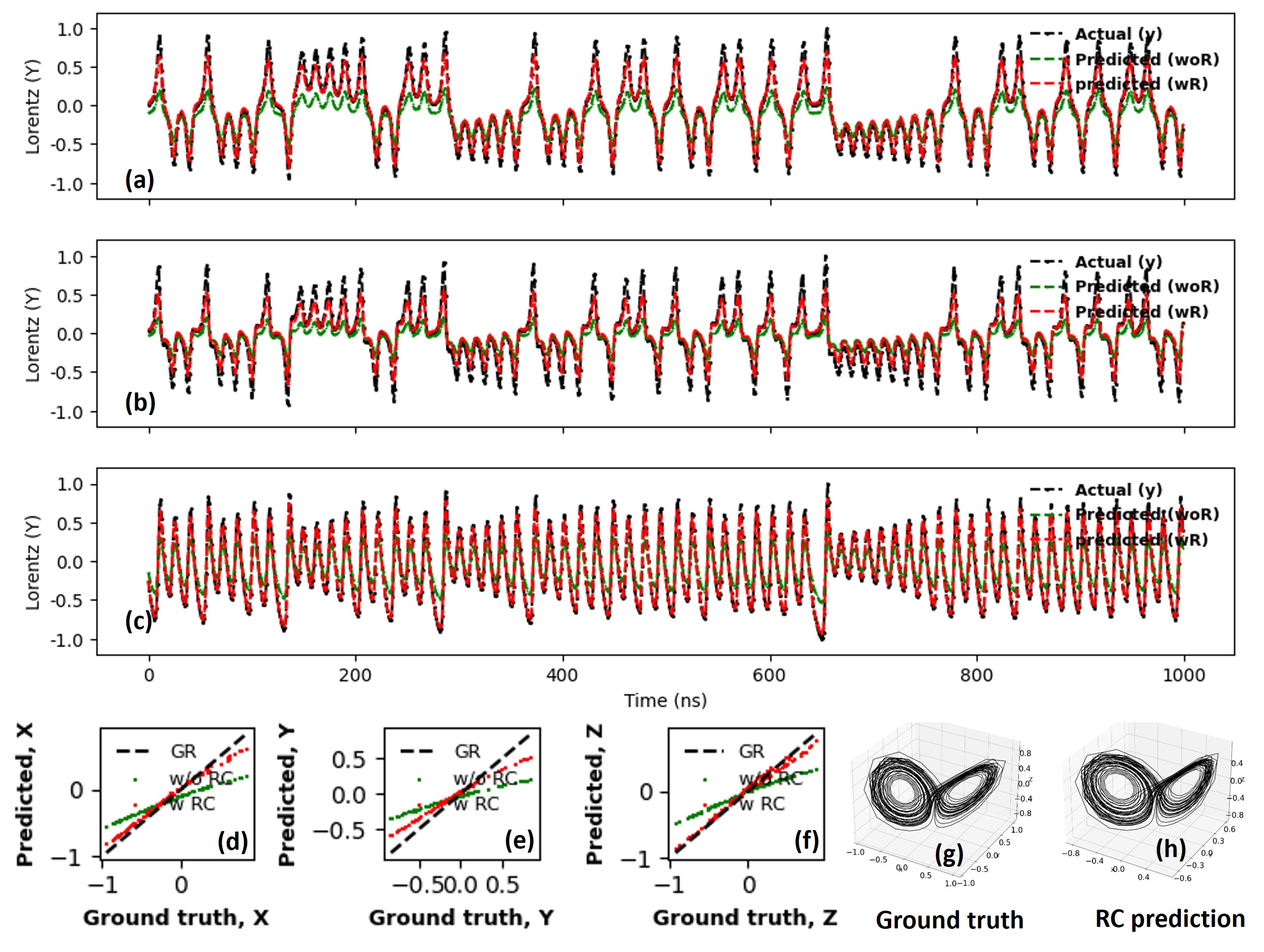}
\caption{\textbf{Reconstruction of the Lorenz time series system.} The ground truth (black) and predicted time series of (a) Lorenz-x, (b) Lorenz-y, and (c) Lorenz-z with (red) and without (green) the dipole-coupling property of the nanomagnets. Comparison of the predicted vs ground truth of (d) Lorenz-x, (d) Lorenz-y, and (f) Lorenz-z. Comparison of Lorenz attract in 3d: (g) Ground truth and (h) Reservoir prediction.}
\label{lorenz}
\end{figure*}

\begin{equation}\label{eq:lvnR}
\left\{
\begin{aligned}
    \frac{dx}{dt} &= a(y-x) \\
    \frac{dy}{dt} &= x(b-z)-y \\
    \frac{dz}{dt} &= xy-cz
\end{aligned}
\right.
\end{equation}

\begin{equation} \label{eq:mse}
\text{MSE} = \frac{1}{N} \sum_{i=1}^{N} \left( y_i - \hat{y}_i \right)^2
\end{equation}

where $a=10$, $b=28$, and $a=8/3$ are constant parameters. The time series is generated by numerically solving the equation using MATLAB’s ode45 solver, which employs a fourth-order Runge–Kutta method. The solution is sampled at uniform time intervals of 0.01, resulting in a total of 2000 data points. The data is rescaled to -1 to 1 and then fed into the reservoir sequentially and the reservoir data is trained with a single neural network layer with only 50 virtual nodes (details in methods section) and tested for accuracy. 90\% of the data are randomly picked for training and the rest of the data are used to test the reservoir. 

The results of the Lorenz time series prediction task are presented in Fig. 3. The top three subplots display the reservoir’s performance in capturing the 
x, y, and z dynamics of the Lorenz system, showing the ground truth, the predicted values after training with reservoir data, and the predicted output without using reservoir response. 

To more clearly demonstrate the impact of the reservoir on prediction accuracy, Figs. 3(a), 3(b), and 3(c) show scatter plots comparing the predicted and actual values. These plots indicate a significant performance improvement when using the dipole-coupled reservoir compared to predictions made without it. The mean squared error (MSE) are 0.0073, 0.0146, and 0.0027 for x, y, and z, respectively, which are an order of magnitude better than the case without the reservoir. The majority of the prediction errors occur near the boundaries of non-linearity, specifically around +1 and -1, which correspond to the transition regions. These errors can potentially be minimized through an optimized coupling configuration tailored for the specific application.

The Lorenz task was performed both with and without incorporating dipolar coupling between nanomagnets. The inclusion of dipole interactions leads to substantially higher prediction accuracy. This improvement is evident in Figs. 3(d), 3(e), and 3(f), which highlight enhanced performance during both training and testing phases.

Finally, the 3D trajectory comparison shown in Figs. 3(g) and 3(h) further confirms the accuracy of the reservoir. The predicted trajectory closely matches the true Lorenz attractor, underscoring the reservoir’s capability in modeling complex time-series dynamics.

\begin{figure}
\centering
\includegraphics[width=\columnwidth]{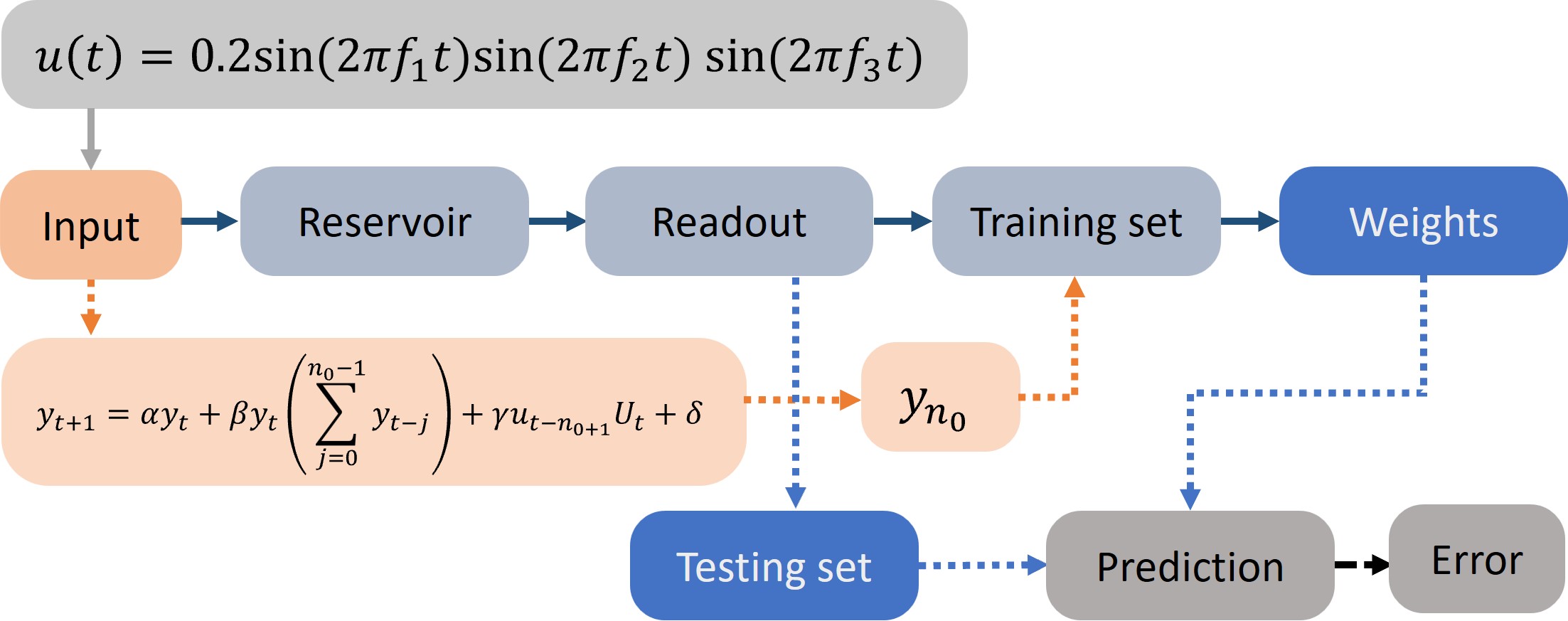}
\caption{
\textbf{Non-linear autoregressive moving average (NARMA) task.} Schematic diagram of the non-linear NARMA task. The input time sequence is fed through the reservoir and the output is trained with ground truth values of NARMA-X (NARMA-2, NARMA-10). The obtained weights are used to reconstruct the NARMA-2 and NARMA-10. The $y_2$ and $y_{10}$ are reconstructed without extracting the response from reservoir and solely training the inputs of NARMA.}
\label{fig:narmasetup}
\end{figure}

\subsection{\label{subsec:narma} Non-linear autoregressive moving average (NARMA) task}

Non-linear Autoregressive Moving Average (NARMA) is a widely recognized benchmark task used extensively to assess and compare the computational abilities of dynamical systems. This task involves driving the system with random input sequences, as specified by the eq. 6 below. The desired output is then produced by the NARMA model, as described by the second equation below, in conjunction with the input series from the first equation \cite{nakajima2013soft, bhovad2021physical}. The primary function of the reservoir in this context is to replicate these predefined dynamics when subjected to the same input.

\begin{equation} \label{eq:narmaut}
u(t) = A \sin(2\pi f_1 t) \sin(2\pi f_2 t) \sin(2\pi f_3 t)
\end{equation}

\begin{equation} \label{eq:narmay}
y_{t+1} = \alpha y_t + \beta y_t \left( \sum_{j=0}^{n_0-1} y_{t-j} \right) + \gamma u_{t-(n_0-1)} u_t+ \delta
\end{equation}

\begin{equation} \label{eq:nrmse}
\text{NRMSE} = \frac{\sqrt{\frac{1}{N} \sum_{i=1}^{N} \left( y_i - \hat{y}_i \right)^2}}{\sigma_y}
\end{equation}

Here, the amplitude A=0.3, the frequencies $f_1$, $f_2$, $f_3$ are $2.11 \times 10^{-3}$, $3.73 \times 10^{-3}$, $4.11 \times 10^{-3}$ respectively, the NARMA order $n_0$, the ($\alpha$, $\beta$, $\gamma$, $\delta$) are set to (0.3, 0.05, 1.5, 0.1).
To elaborate further, the NARMA task is crucial in evaluating how well a dynamical system can process and respond to complex, non-linear input sequences. The system's performance is evaluated based on its ability to accurately predict the target output $y_{t+1}$ generated by the NARMA model. This involves not only understanding the current input $y_{t}$ but also how past inputs $y_{t-j}$ affect the current output, highlighting the system's memory and computational depth. The physical reservoir, typically a dynamic system, attempts to learn and mirror these intricate dynamics, making it a vital component in this benchmarking process.

The process starts by feeding the normalized 2500 input data points into the reservoir, whose output is then used for training. The input time-series used is shown in Fig. 5a. In the case of the NARMA task, the corresponding outputs for NARMA-2 and NARMA-10 are also fed back into the reservoir, but they are not involved in the training process. This sets the NARMA task apart from other time-series tasks, where both the output data are typically trained on and separate untrained data are used for testing. Instead, these NARMA outputs, along with the trained reservoir weights, are utilized to reconstruct the NARMA-$n_0$ outputs where $n_0$ relates to the depth of the memory and nonlinearity.

As shown in Fig. 4 the reservoir receives the input sequence, transforming it through its dynamic structure to produce an output that undergoes training. This training adjusts the internal weights of the reservoir to better mimic the desired behavior. In contrast, the NARMA outputs, which represent the target nonlinear sequences, are introduced to the reservoir but remain untrained to serve as a benchmark or reference. The goal is to use the trained weights and these reference NARMA outputs to accurately recreate specific NARMA sequences. This approach demonstrates the reservoir's ability to learn and reproduce complex temporal patterns inherent in non-linear systems.

The response of the reservoir to the input sequence is trained with a single layer neural network. The training process is further elaborated in the methods section. The response of the reservoir due to the NARMA-2 and NARMA-10 are tested and the results are shown in Figs. 5(b) and 5(c). First 1000 time-steps are displayed in the figure. The normalized root mean square errors are 0.0672 and 0.17 for NARMA-2 and NARMA-10 tasks, respectively. We note that, the performance can be much enhanced with an optimized dipole-coupled nanomagnet arrays for any particular task.

 \begin{figure*}[t]
\centering
\includegraphics[scale=0.65]{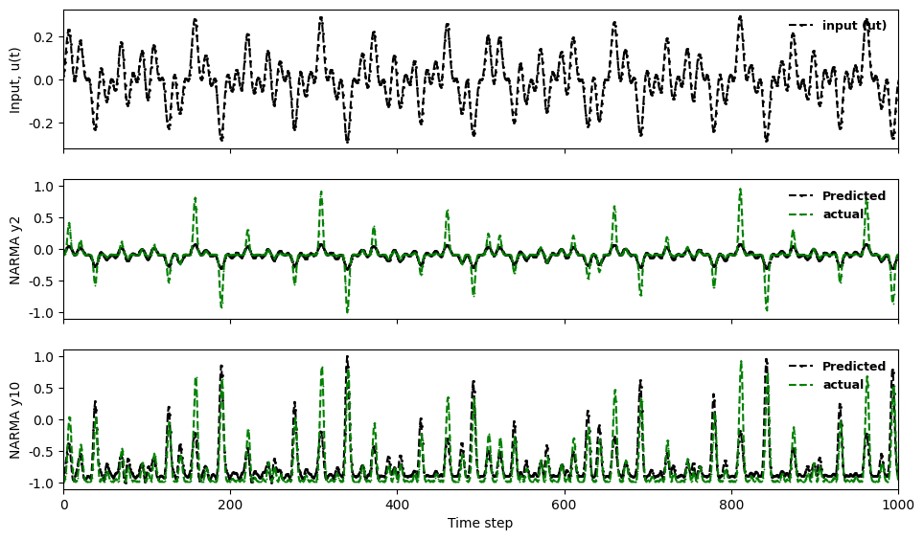}
\caption{\textbf{Performance of non-linear auto-regressive moving average: NARMA-2 and NARMA-10.} \textbf{(a)} The input of the NARMA task (defined by the equation 6). \textbf{(b)} The ground truth values and predicted value of NARMA-2, NMRSE: 0.053 \textbf{(c)} The ground truth values and predicted value of NARMA-10, NMRSE: 0.170 (First 1000 time steps data are displayed).}
\label{simulationsetup}
\end{figure*}

\subsection{\label{subsec:thermal} Reservoir Performance with Defects}

So far the nanomagnets are considered ideal, but to quantify the effect of the imperfections which are common in fabricated nanomagnets we introduce material inhomogeneities associated with the polycrystalline structure of experimentally fabricated nanomagnets and estimated the NARMA performance. For this purpose, three types of material disorder were incorporated into the micromagnetic simulations: spatial variations in uniaxial magnetic anisotropy, deviations in the local magnetic easy-axis orientation, and reduced intergranular exchange coupling. The magnetic elements were discretized into approximately 4 nm grains using a Voronoi tessellation. A summary of the imperfections and their definition is given in the table.

The anisotropy and easy-axis disorder were implemented in element A, which receives the time-dependent anisotropy excitation. The intergranular exchange modification was applied within all five magnetic elements. The three types of disorder were varied simultaneously to construct five progressively more disordered configurations summarized in Table 1.

\begin{table}
\caption{\label{tab:simpar}Parameters used to represent different levels of microstructural disorder.}
\begin{ruledtabular}
\begin{tabular}{lccc}
\makecell[l]{Disorder\\level} & 
\makecell[c]{Anisotropy\\variation (\%)} & 
\makecell[c]{Easy-axis\\perturbation} & 
\makecell[c]{Exchange\\scaling factor} \\ \hline
Defect-free & 0  & 0    & 1.00 \\
Low         & 5  & 0.01 & 0.95 \\
Medium      & 10 & 0.03 & 0.90 \\
High        & 20 & 0.08 & 0.75 \\
Extreme     & 30 & 0.15 & 0.60 \\
\end{tabular}
\end{ruledtabular}
\end{table}

\begin{figure}
\centering
\includegraphics[width=\columnwidth]{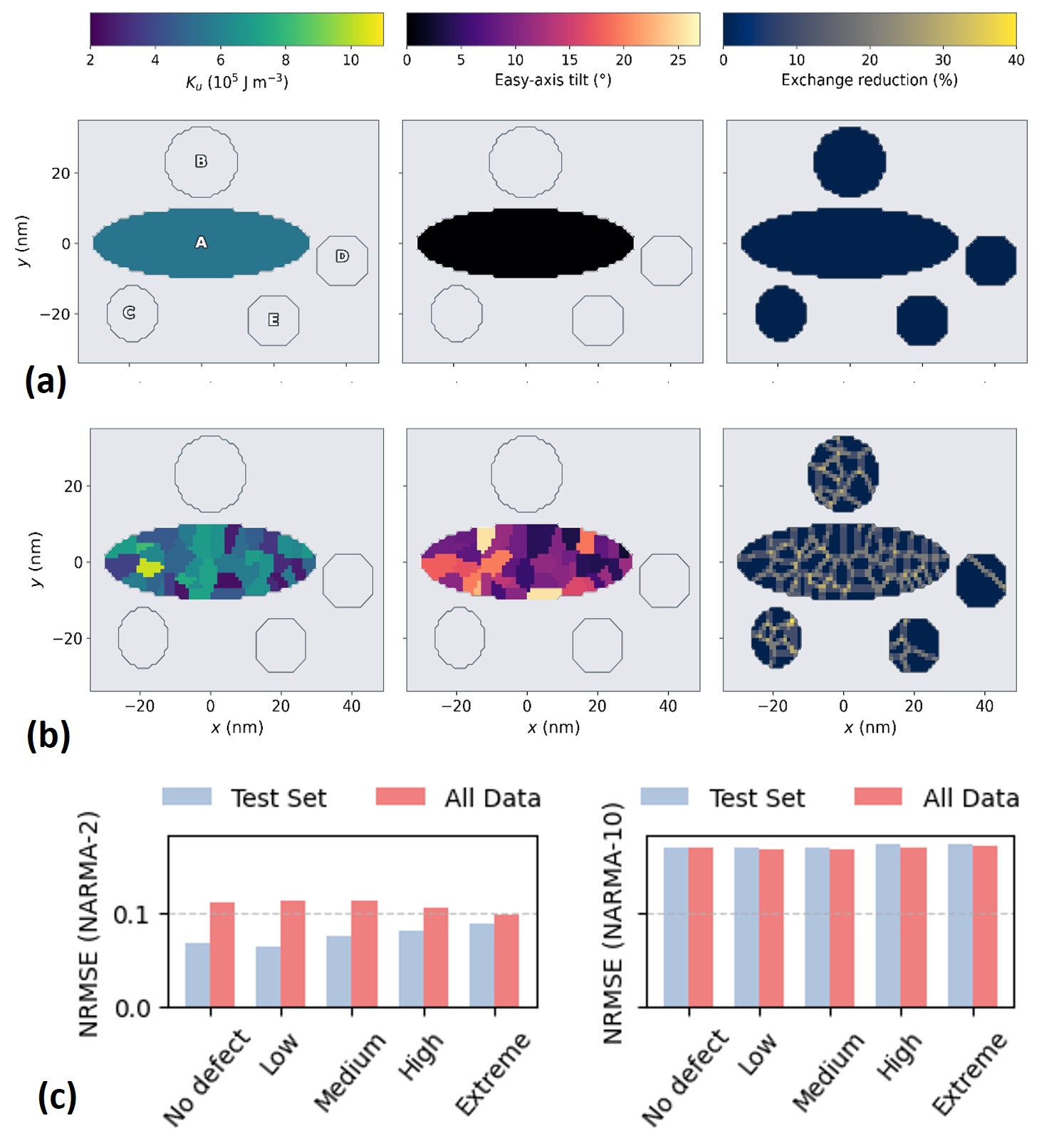}
\caption{
\textbf{Non-linear autoregressive moving average (NARMA) task with defects.} Spatial distributions of magnetic anisotropy, easy-axis orientation, and intergranular exchange reduction for (a) medium, and (b) extreme disorder conditions. (c) NRMSE in different disorder conditions for NARMA-2 and NARMA-10.}
\label{fig:narmasetup}
\end{figure}

Fig. 6 shows the spatial distribution of microstructural disorder across the five magnetic elements under different defect conditions. The first, second, and third columns show the grain-dependent variation in perpendicular magnetic anisotropy, the deviation of the local easy-axis orientation from the nominal out-of-plane direction, and the reduction in inter-granular exchange coupling, respectively. As the disorder level increases from low to extreme, the spatial variations in magnetic anisotropy and easy-axis orientation become more significant, while exchange interactions across grain boundaries become weaker. 

We evaluated the nanomagnet reservoir computing device on both short-memory (NARMA-2) and longer-memory (NARMA-10) benchmark tasks under varying disorder. As shown in Fig. 6(c), the normalized root-mean-square error (NRMSE) remains tightly bounded across all tested categories/conditions (roughly within $\sim 0.06\text{--}0.08$ in case of NARMA-2 and $\sim 0.17$ for NARMA-10), demonstrating that the reservoir maintains consistent computational performance and robustness even in the presence of material defects.

\section{Conclusion}

We have demonstrated a universal physical reservoir computing (PRC) architecture based on a compact, dipole-coupled array of shape-anisotropic planar nanomagnets simulated via micromagnetics. The reservoir generates rich nonlinear collective dynamics and fading memory without requiring task-specific hardware redesign. We validated this versatility across distinct computational domains: achieving 100\% classification accuracy for up to three mathematical symbol classes and 90\% across all five classes, accurately reconstructing chaotic Lorenz attractor trajectories and time series, and performing nonlinear NARMA-2 and NARMA-10 benchmark tasks. Furthermore, introducing microstructural disorder, which includes variations in perpendicular magnetic anisotropy, easy-axis tilt, and reduced intergranular exchange coupling does not severely degrade NRMSE of NARMA-2 ($\sim 0.06\text{--}0.08$) and NARMA-10 ( $\sim 0.17$). Together with compatibility with field, VCMA, STT, or SOT driving mechanisms and minimal readout overhead, dipole-coupled nanomagnet arrays offer a promising, energy-efficient platform for multi-task edge computing.

\section{Acknowledgments}
M.F.F.C. and J.A. acknowledge National Science Foundation ECCS-EPSRC award \#2152601 and the Central Virginia Node (CVN) of the Commonwealth Cyber Initiative's (CCI)  D2RI grants. We acknowledge valuable initial discussion with Prof. Karin Everschor-Sitte and Robin Msiska from University of Duisburg-Essen.



\section{Appendix}
\subsection{\label{subsec:micromagnetics} Micromagnetic Simulation}
All simulations in this work are performed with a uniform cell size of 1x1x2 nm$^3$ in mumax3 micromagnetic simulation. The effective demagnetizing field:
\begin{equation}\label{eq:Fields}
\mathcal{\vec{H}}_{\text{eff}}=\mathcal{\vec{H}}_{\text{anis}}+\mathcal{\vec{H}}_{\text{exchange}}+\mathcal{\vec{H}}_{\text{DMI}}+\mathcal{\vec{H}}_{\text{demag}}
\end{equation}

$\vec{H}_{\text{anis}}$ is the effective field due to uniaxial perpendicular magnetic anisotropy (PMA) which can be modulated using Voltage Control of Magnetic Anisotropy (VCMA)  , $\vec{H}_{\text{exchange}}$ is the effective field due to Heisenberg exchange coupling, $\vec{H}_{\text{DMI}}$  is the DMI interaction (in the case of a skyrmion), and $\vec{H}_{\text{demag}}$  is the field due to the demagnetization energy (shape anisotropy).

The effective field due to the Heisenberg exchange interaction is computed as follows:
\begin{equation}
\vec{H}_{\text {exchange }}=\frac{2 A_{e x}}{\mu_0 M_s} \sum_i \frac{\left(\vec{m}_k-\vec{m}_c\right)}{\Delta_i^2}
\end{equation}
Where k represents the six nearest neighboring cells of the central cell, $\vec{m}_c$ is the magnetization of the central cell, $\vec{m}_k$ is the magnetization of $k^{\text{th}}$  neighboring cell, ${\Delta_k}$ is the cell size in the direction of neighbor k. 

The effective field due to the perpendicular magnetic anisotropy, $\vec{H}_{\text {anis}}$ is given as:
\begin{equation}
\vec{H}_{a n i s}=\frac{2 K_{u 1}}{\mu_0 M_s}(\vec{z} \cdot \vec{m}) \vec{z}
\end{equation}

Here, the first order uniaxial anisotropy constant is $k_{\text{u1}}$, the magnetic permeability of free space is $\mu_{\text{0}}$, and $\vec{z}$ is the unit vector corresponding to the anisotropy direction.

\subsection{\label{subsec:training} Hysteresis behaviour: Non-linearity}

The dipole-coupled nanomagnet reservoir exhibits distinct nonlinear behavior, which is evident in its collective hysteresis response. While individual nanomagnets within the system display standard hysteresis loops with characteristic saturation and coercive fields, the coupled system deviates from this behavior. The combined hysteresis loop of the reservoir is segmented, lacking the smooth, symmetric form typically associated with isolated nanomagnets. This segmented behavior arises from the interplay of dipolar interactions among the nanomagnets, where the magnetic state of each element influences and is influenced by the states of its neighbors. Such interdependencies lead to collective switching events, where groups of nanomagnets switch in a correlated and often non-continuous manner.

This emergent segmented hysteresis is a strong indicator of the nonlinear dynamical properties of the reservoir. The fact that the overall response is not a linear superposition of individual magnetizations highlights the complexity of the system’s internal state space. Nonlinearity is a critical property for reservoir computing systems, enabling them to transform input signals into high-dimensional representations that are sensitive to input variations and temporal dependencies. Thus, the observed segmented hysteresis in the dipole-coupled nanomagnet reservoir directly supports its suitability for physical reservoir computing by providing the nonlinearity required for effective computational processing.

\begin{figure}
\centering
\includegraphics[width=\columnwidth]{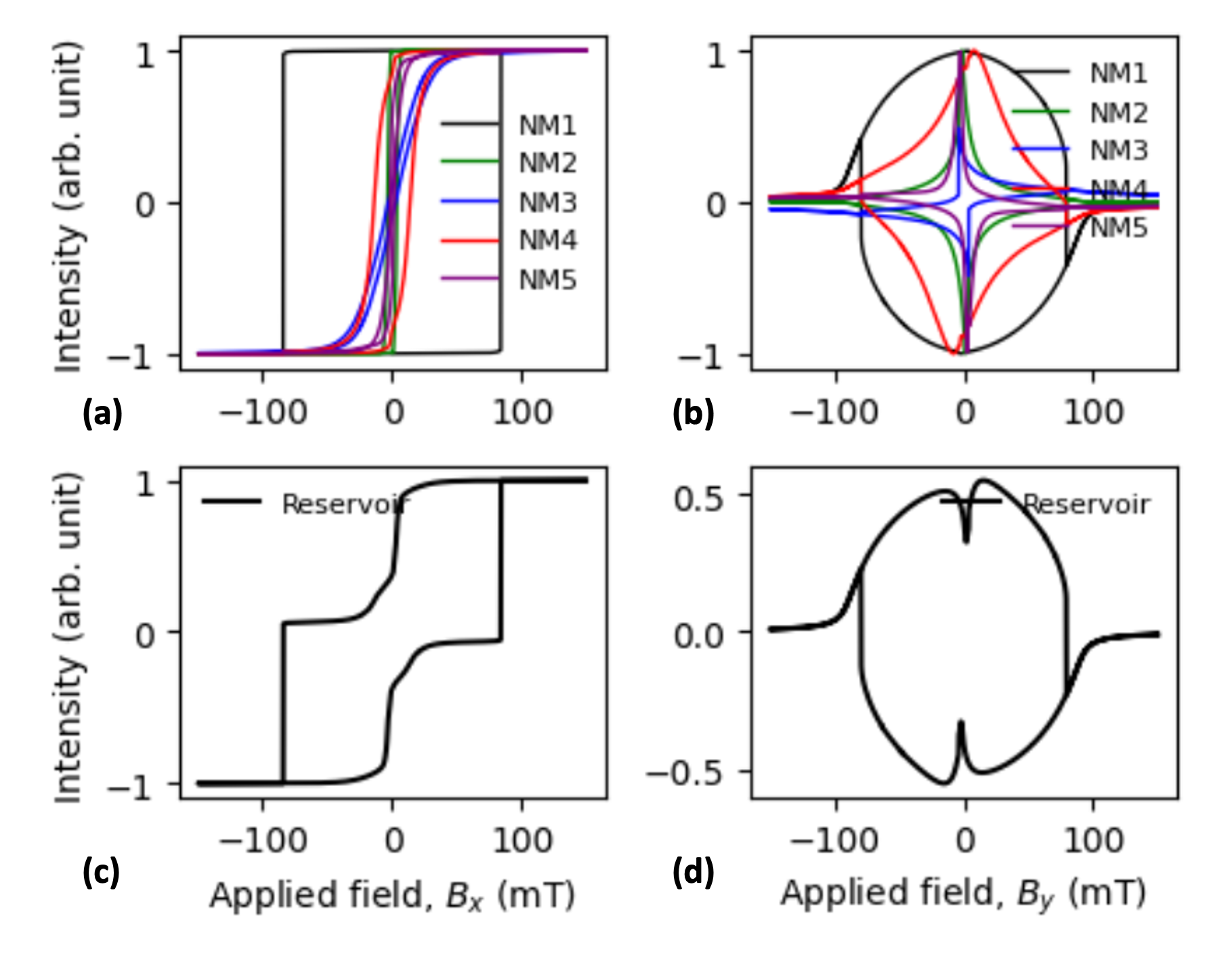}
\caption{\textbf{Non-linearity and magnetic hysteresis characteristics of the nanomagnets and the reservoir computing device.} (a, b) Individual normalized magnetization responses (intensity in arbitrary units) of the five isolated nanomagnets as a function of an applied magnetic field along the x-axis ($B_x$, panel a) and the y-axis ($B_y$, panel b). (c, d) Collective hysteresis loops of the coupled reservoir computing device, under an applied field along the x-axis ($B_x$, panel c) and the y-axis ($B_y$, panel d).}
\label{fig:hysteresis}
\end{figure}

\begin{figure}
\centering
\includegraphics[width=\columnwidth]{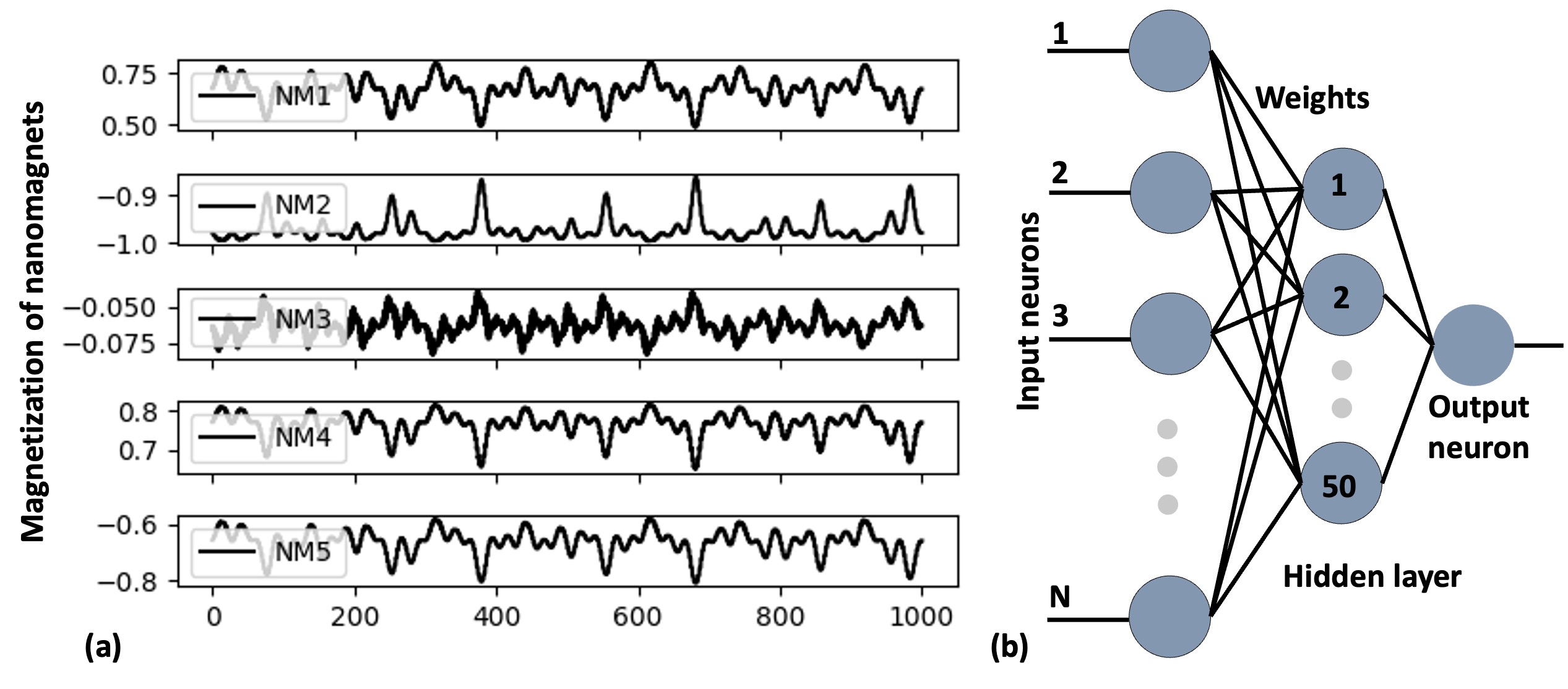}
\caption{\textbf{Reservoir response and training network for Lorenz and NARMA task.} (a) The responses of the nanomagnets in the reservoir subjected to the input signal of NARMA task. (b) A single layer perceptron used to train the reservoir outputs for Lorenz task and NARMA task.}
\label{fig:narma_nrmse}
\end{figure}

\begin{figure}
\centering
\includegraphics[width=\columnwidth]{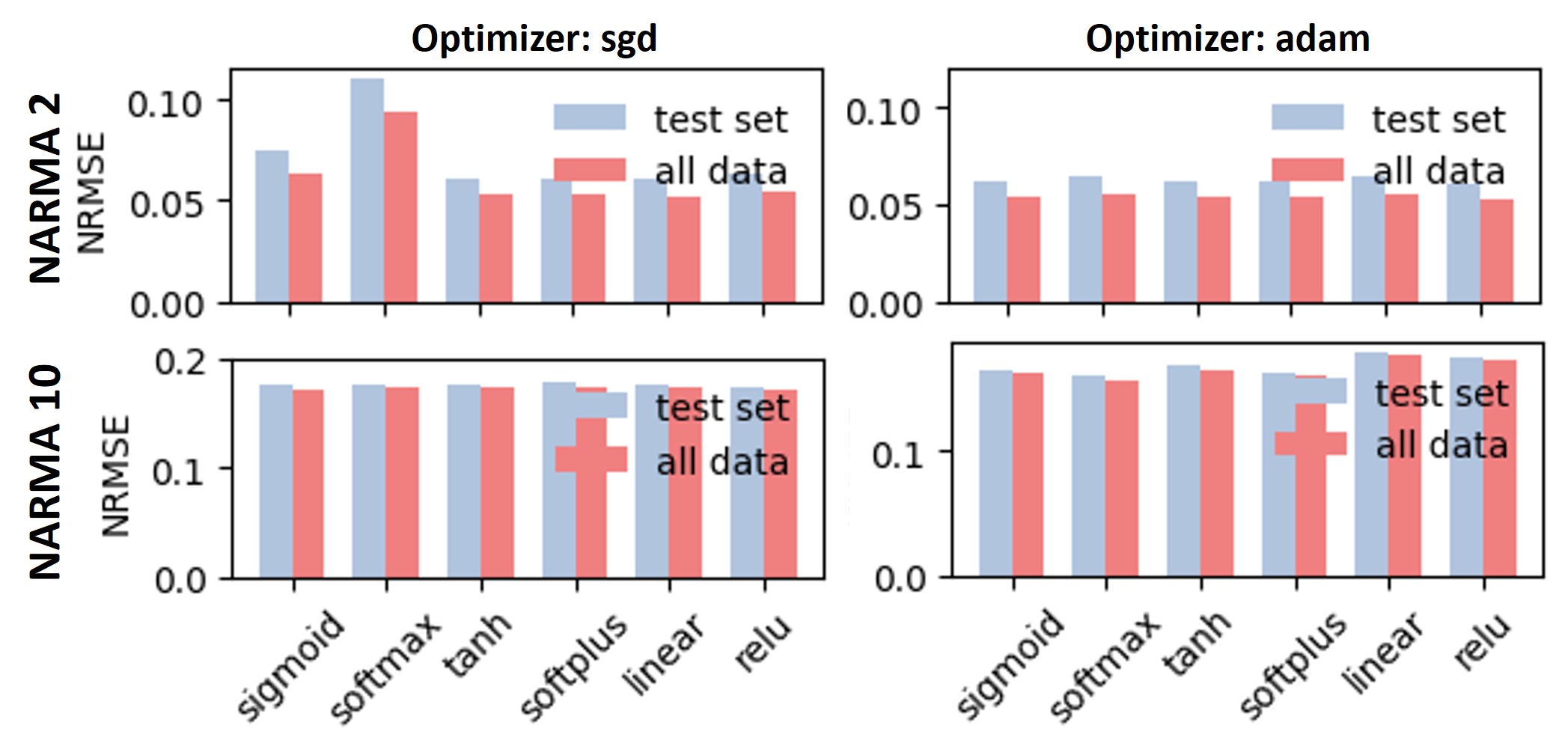}
\caption{\textbf{Activation functions and optmizers on NRMSE of NARMA task.} The effect of different activation functions (sigmoid, softmax, tanh, softplus, linear, and relu) and different optimizer on NRMSE of NARMA-2 AND NARMA-10.}
\label{fig:narma_nrmse}
\end{figure}

\subsection{\label{subsec:training} Modeling of Microstructural Defects}

Spatial variation in magnetic anisotropy. Grain-dependent variations in the perpendicular magnetic anisotropy were introduced by assigning a normally distributed perturbation to the nominal anisotropy constant. For each grain $g$, the anisotropy was defined as

\begin{equation}
    K_{u}^{g} = K_{0}(1 + \sigma_{k}\xi^{g})
\end{equation}
where $K_{0} = 5.5 \times 10^{5}\text{ J/m}^3$ denotes the nominal anisotropy constant, $\sigma_{k}$ represents the relative disorder amplitude, and $\xi^{g}$ is a random variable drawn from a standard normal distribution.

Variation in magnetic easy-axis orientation. Crystallographic misalignment was modeled by introducing random perturbations to the local magnetic easy-axis vector. The components of the anisotropy-axis vector assigned to each grain were specified as

\begin{equation}
    \mathbf{u}^{g} = \left(\eta \xi_{x}^{g},\, \eta \xi_{\gamma}^{g},\, 0.9\left[1 + \eta \xi_{u}^{g}\right]\right)
\end{equation}
where $\eta$ controls the magnitude of the perturbation and the $\xi$ terms denote independently sampled standard normal random variables. Increasing $\eta$ produces progressively greater deviations from the nominal out-of-plane easy-axis orientation.

Intergranular exchange coupling. The intergranular exchange interaction was scaled relative to the nominal exchange coupling according to

\begin{equation}
    A_{ij} = f_{\mathrm{ex}} A_{0}
\end{equation}
where $A_{0}$ represents the reference exchange stiffness and $f_{\mathrm{ex}}$ is the intergranular exchange scaling factor.

\subsection{\label{subsec:training} Training methods}

The reservoir response for different tasks are trained and tested to accomplish several benchmarking task. The training for the classification task is done using the Moore-Penrose pseudoinverse method shown in equations 2 and 3. 

For other tasks, such as Lorenz attractor and NARMA tasks training is done by simple neural network. The schematic of the neural network is given in Fig. 9b. Fig. 9a shows the reservoir response due to the inputs of the NARMA task defined by equation 6. The NRMSE varies with the configuration of the traning network. In Fig. 10, we show NRMSE for different optimizers such as sgd and adam, for different activation function such as sigmoid, softmax, tanh, softplus, linear, relu for both NARMA-2 and NARMA-10 tasks.

\subsection{\label{subsec:training} Short term memory and parity capacity}

Non-linearity and memory property define the performance of a physical reservoir. An effective reservoir should respond to the inputs in a consistent way with distinguishable response with different inputs.

To assess these critical properties, we conducted two key evaluations: the short-term memory (STM) task and the parity check task \cite{bertschinger2004edge}. The STM task measures the reservoir's memory capacity by introducing delayed versions of the input signal and evaluating how well the system can retain and reflect these past inputs. Below, we define the teacher data used for the STM task:

\begin{equation}
y_{\text{STM}}^{(n,d)} = i_s (n-d)
\end{equation}

here, $i_s(n)$ represents the $n^{th}$ sine/square signal and $d$ is the introduced delay.  The duration of each of the sine/square signal is 2 $ns$, thus delay, d=1 corresponds to 2 $ns$ and so on. 

\begin{figure*}[t]
\centering
\includegraphics[scale=0.65]{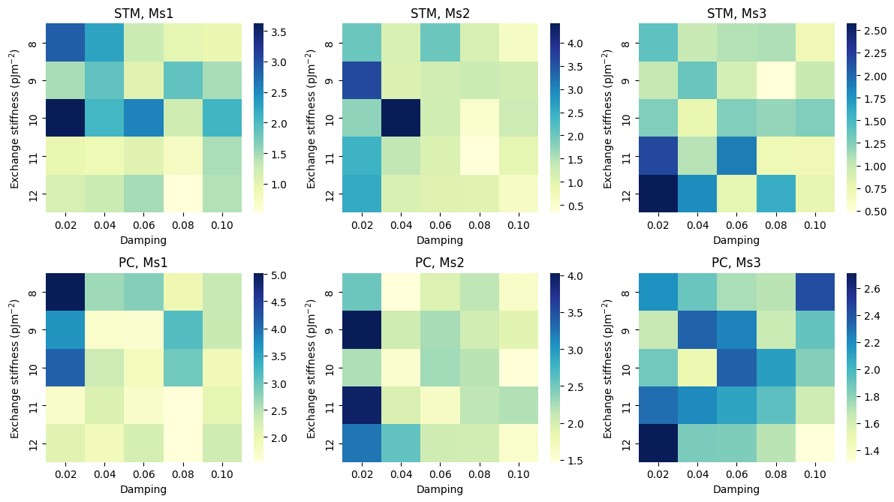}
\caption{{\textbf{Parametric analysis: STM and PC capacities.} Short term memory and parity check capacities of dipole-couple reservoir in different material parameter ranges of exchange stiffness, saturation magnetization, and damping constant. Low damping materials tend to have higher capacities due to their slow dynamics and extended non-linearity as well as memory.}
}

\label{fig_stmpc}
\end{figure*}

In contrast, the parity check (PC) task is designed to evaluate the reservoir’s capacity for non-linear computation. This task reflects the non-linear characteristics of the system, which are crucial indicators of its computational power and also help facilitate effective training. The PC task introduces non-linearity by applying a modulo-2 operation to the sum of the input signal $i_s(n)$ over a specified delay $d$. The resulting output of the parity check task is denoted as $y_{pc}^{n,d}$:

\begin{equation}
y_{\text{PC}}^{(n,d)} = \left[ \sum_{k=0}^{d} i_s(n - d + k) \right] \mod 2, \quad d \neq 0
\end{equation}

The STM capacity, and the PC capacity, denoted as, are both quantified by summing the squared correlation coefficients $r^2$ between the reservoir’s output $y_{out}$ and the corresponding teacher signal $y_{STM}$ or $y_{PC}$ across a range of time delays. Specifically, these capacities are calculated over a finite delay window from $d=1$ to a maximum delay $d_{max}$, which in this study is set to 30. The squared correlation coefficient $r^2$ at each delay measures how accurately the reservoir output tracks the desired target, thereby indicating how well the system retains memory (in the case of STM) or performs non-linear computation (in the case of PC) over time.

\begin{equation}
r^{2}(d) = \frac{\operatorname{cov} \left[ y_{\text{STM/PC}}^{(n,d)}, y_{\text{out}} \right]}{\operatorname{var} \left[ y_{\text{STM/PC}}^{(n,d)} \right] \operatorname{var} \left[ y_{\text{out}} \right]}
\end{equation}

\begin{equation}
C_{\text{STM/PC}} = \sum_{d=1}^{d_{\max}} \left[ r_{\text{STM/PC}}(d) \right]^2
\end{equation}

In this study, we investigated the STM and PC capacities across a range of material parameters, aiming to identify either a suitable material or an optimal range of parameters that support strong reservoir computing performance with a dipole-coupled nanomagent-based reservoir. To this end, we conducted micromagnetic simulations of the reservoir system while systematically varying key material properties: damping, $\alpha$ (from 0.02 to 0.10), exchange stiffness, $A_{ex}$ (from 8 pJ/m² to 12 pJ/m²), and saturation magnetization $M_s$, using three representative values $0.8 $×$ 10^{6}$ A/m, $1.0 $×$ 10^{6}$ A/m, and $1.2 $×$ 10^{6}$ A/m. The analysis shows that both STM and PC capacities generally increase as the damping parameter decreases, regardless of the saturation magnetization level (Fig. 6). For lower $M_s$ ($0.8 $×$ 10^{6}$ A/m), the best capacities were achieved with low damping and low exchange stiffness. In contrast, at a higher $M_s$ values ($1.2 $×$ 10^{6}$ A/m), higher capacities were obtained when low damping was combined with higher exchange stiffness.

\renewcommand{\bibsection}{\section*{References}}
\bibliography{reservoir_dipole}

\end{document}